\documentclass[a4paper,11pt]{article}
\usepackage{jinstpub} 
\usepackage{graphicx} 

\definecolor{bmcolor}{RGB}{200,10,20}

\title{\boldmath A high-sensitivity Radon Monitoring Ensemble (RaMEn) for fabrication of next-generation dark matter detectors}

\author[a,b]{Zachary Kronlage,}
\author[b]{Astrid Anker}
\author[b]{and Brian Mong}
\affiliation[a]{Department of Physics, University of California, Berkeley, CA 94720, USA}
\affiliation[b]{SLAC National Accelerator Laboratory, Menlo Park, CA 94025, USA}

\emailAdd{zakronlage@berkeley.edu}
\emailAdd{bmong@slac.stanford.edu}

\abstract{
As dark matter detector sensitivity improves there is an increasing necessity to minimize unwanted radioactive backgrounds.
A non-negligible source of radioactive background in these experiments comes from radon progeny plating out on detector surfaces, so detector components are often constructed in radon-reduced cleanrooms.
Existing commercial instruments are primarily designed to measure radon in air for high-radon environments as regulated by the US-EPA. 
This work presents the Radon Monitoring Ensemble (RaMEn), a portable, inexpensive and ultra-sensitive instrument for monitoring airborne radon at low levels found in radon-suppressed cleanrooms. 
Ultimately, the RaMEn (with a designed sensitivity on the order of 0.1 Bq/$\text{m}^3$) is intended to serve as a piece in a pipeline of next-generation detector tools that will contribute to ongoing efforts to improve sensitivity in fundamental physics experiments.
}
\begin{document}
\maketitle

\section{Introduction}
Particularly puzzling evidence for dark matter was observed and recorded in the 1970s by Vera C. Rubin when her observations of galaxy rotation curves deviated from predictions based on visible matter~\cite{VC_Rubin}.
The large discrepancy between the predicted and observed rotational velocity curves, especially at large distances, was theorized to only be possible with the existence of some non-luminous invisible mass, or dark matter.
The ``WIMP'', or Weakly Interacting Massive Particle, was then proposed as a leading dark matter candidate, only capable of interacting through the weak and gravitational forces with Standard Model particles~\cite{WIMP}.
The LUX-ZEPLIN (LZ) Experiment is a dual-phase time projection chamber (TPC) with approximately 7 tonnes of active liquid xenon (LXe) mass built to detect these WIMPs through elastic scattering interactions with xenon nuclei which produce scintillation and ionization signals that the detector can measure~\cite{LZ_NIMA}. 
Other leading dual-phase LXe TPC experiments include PandaX~\cite{PandaX} and XENONnT~\cite{xenonnt}.
The XENON-LUX-ZEPLIN-DARWIN (XLZD) detector is a planned next-generation experiment in the search for dark matter that probes smaller WIMP-nucleon cross-sections with its larger target volume~\cite{XLZD}.
XLZD is also being designed to be a world-class detector for other rare physics phenomena like neutrinoless double beta decay search~\cite{Aalbers2025} and neutrino physics~\cite{Aalbers2022}.

Background sources of ionizing radiation can produce signals that mimic particle interactions of interest, limiting sensitivity of detectors and widening uncertainty bounds.
For example, a major background source is from the airborne progeny of $^{222}\text{Rn}$ that can plate onto detector walls and surfaces during fabrication and assembly~\cite{piepke}.
The $^{210}\text{Pb}$ that ultimately gets produced by the progeny serves as an irreducible nearly constant source of background events, proportional to the $^{222}\text{Rn}$ exposure over the lifetime of a low background experiment.
This radiation source, combined with detector effects such as photomultiplier tube dark counts~\cite{DCR}, delayed electron emission~\cite{ee}, and other effects can cause accidental coincidences that can be confused with physically meaningful signals.
Radon concentrations in the United States can range from 10--100~Bq/m$^{3}$, depending on several factors such as location, soil conditions and the seasons~\cite{USGS}.
One mitigation strategy is to reduce the rate of background events by minimizing the exposure of detector materials to $^{222}\text{Rn}$ during construction and assembly.
As such, experiments searching for neutrinos or dark matter that are also sensitive to $^{210}\text{Pb}$ commonly utilize radon-reduced cleanrooms~\cite{tekl2021, Street2018, LZ_NIMA, borexino_low_radon, darkside} to reduce their radon exposure by at least two orders of magnitude~\cite{orders_of_borexino}.
This necessarily requires reliable tools to monitor if the radon concentrations in the cleanroom ever fluctuate due to malfunctions or degradations in the radon suppression system.
This can provide workers with actionable time to cover exposed detector surfaces to limit the amount of further radon progeny plate-out, with higher instrument sensitivity reducing the amount of time it takes to identify issues with the radon suppression system. 
In this paper, we introduce an electrostatic chamber (ESC)-based $^{222}\text{Rn}$ monitor under development at SLAC.
While this application of ESCs is not itself novel~\cite{Takeuchi1999, Kiko2001, kamioka}, RaMEn's combined portability, low cost, high sensitivity and open-source design is novel to our knowledge. 
Finally, while there are other options to removing $^{210}$Pb such as acid-etching surfaces~\cite{acid_etch}, this method is not compatible with many complex assemblies, severely limiting its broad application.
\begin{figure}
    \centering
    \includegraphics[width=1\linewidth]{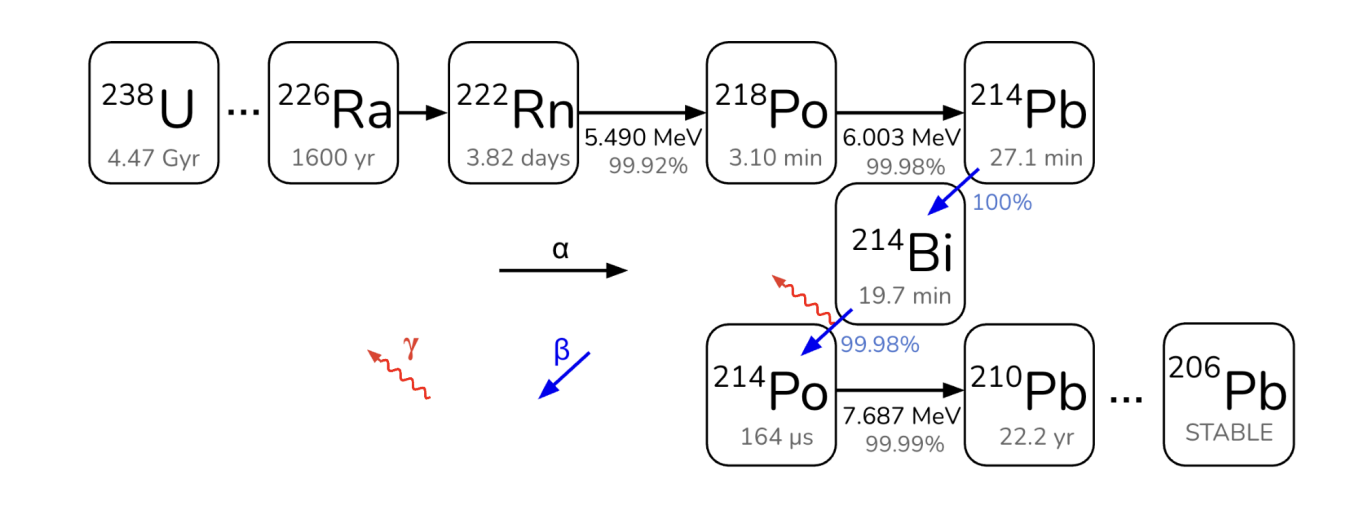}
    \caption{The decay chain containing $^{222}\text{Rn}$. Once airborne Rn decays into metals, often positively ionized~\cite{pos_rate}, that then plate out on surfaces, especially those with static charge. The long-lived $^{210}\text{Pb}$ builds up during exposure and decays away with a 22-yr half life. Credit: \cite{Anker_ESC}}
    \label{fig:progeny}
\end{figure}

\section{The Radon Monitoring Ensemble}
\subsection{ESC Design}
\label{sec:design}
\begin{figure}
    \centering
    \includegraphics[width=1\linewidth]{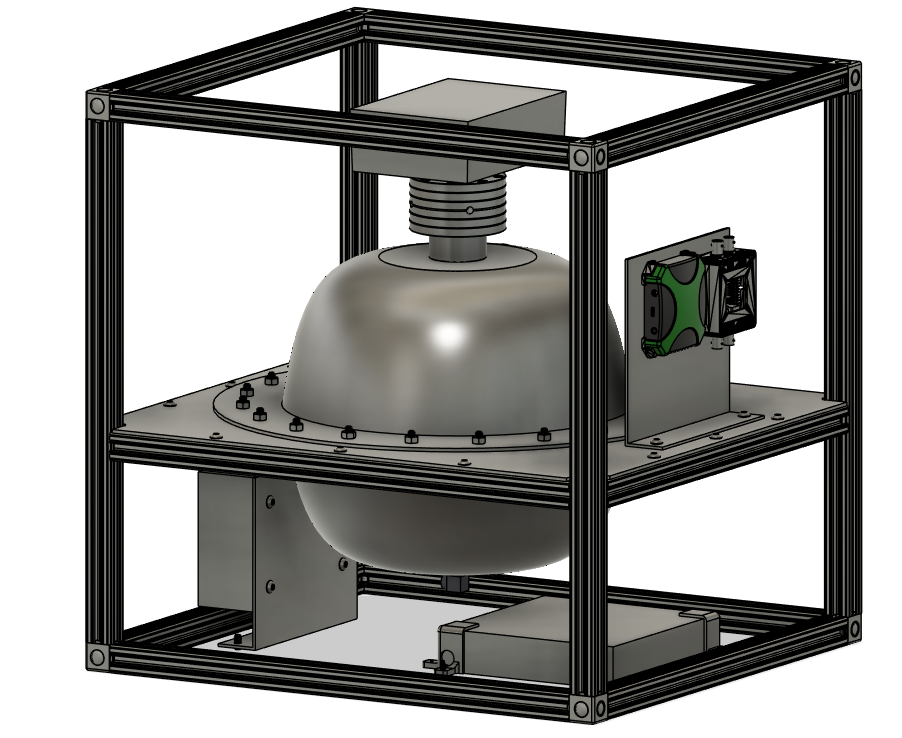}
    \caption{The RaMEn CAD model as seen in Autodesk Fusion.}
    \label{fig:cad}
\end{figure}
RaMEn monitors radon concentrations by electrostatically drifting positively ionized radon progeny (produced in approximately 90\% of decays~\cite{pos_rate}) to a negatively biased diode at the top of the $0.015$~m$^{3}$ measuring chamber, where they are collected.
There, the progeny continue to decay following the decay series (figure~\ref{fig:progeny}).
Subsequent $\alpha$-decays in the series have a 50\% chance of depositing energy into the photodiode, releasing charge proportional to the $\alpha$-energy that can be measured.
It is important to note that in order to accurately reflect the ambient air around the detector, the chamber needs active air exchange.
It is also preferred to measure dry air in an ESC because humidity is known to reduce the ion drift efficiency~\cite{radon_humidity}.

Existing commercial instruments have measurement volumes less than $0.001$~m$^{3}$~\cite{Rad8} compared to RaMEn's $0.015$~m$^{3}$ measuring chamber.
Larger chambers sample larger volumes of air while the drift efficiency is largely unchanged (given a high enough electric field~\cite{Kiko2001}), making chamber size the most effective means of improving sensitivity.
Existing high-sensitivity ESC designs, including those produced at SLAC~\cite{Anker_ESC}, are designed to measure the radon emanation of parts in a closed system; these systems are costly and bulky due to their ultra-high vacuum (UHV) components.
The RaMEn will directly sample the surrounding air, thus UHV seals are not required.
Instead, we have opted to use light and inexpensive mixing bowls for the chamber body to serve as a more accessible design for a large counting volume.

\begin{figure}[htbp]
    \centering
    \includegraphics[angle=-90, width=0.4\linewidth]{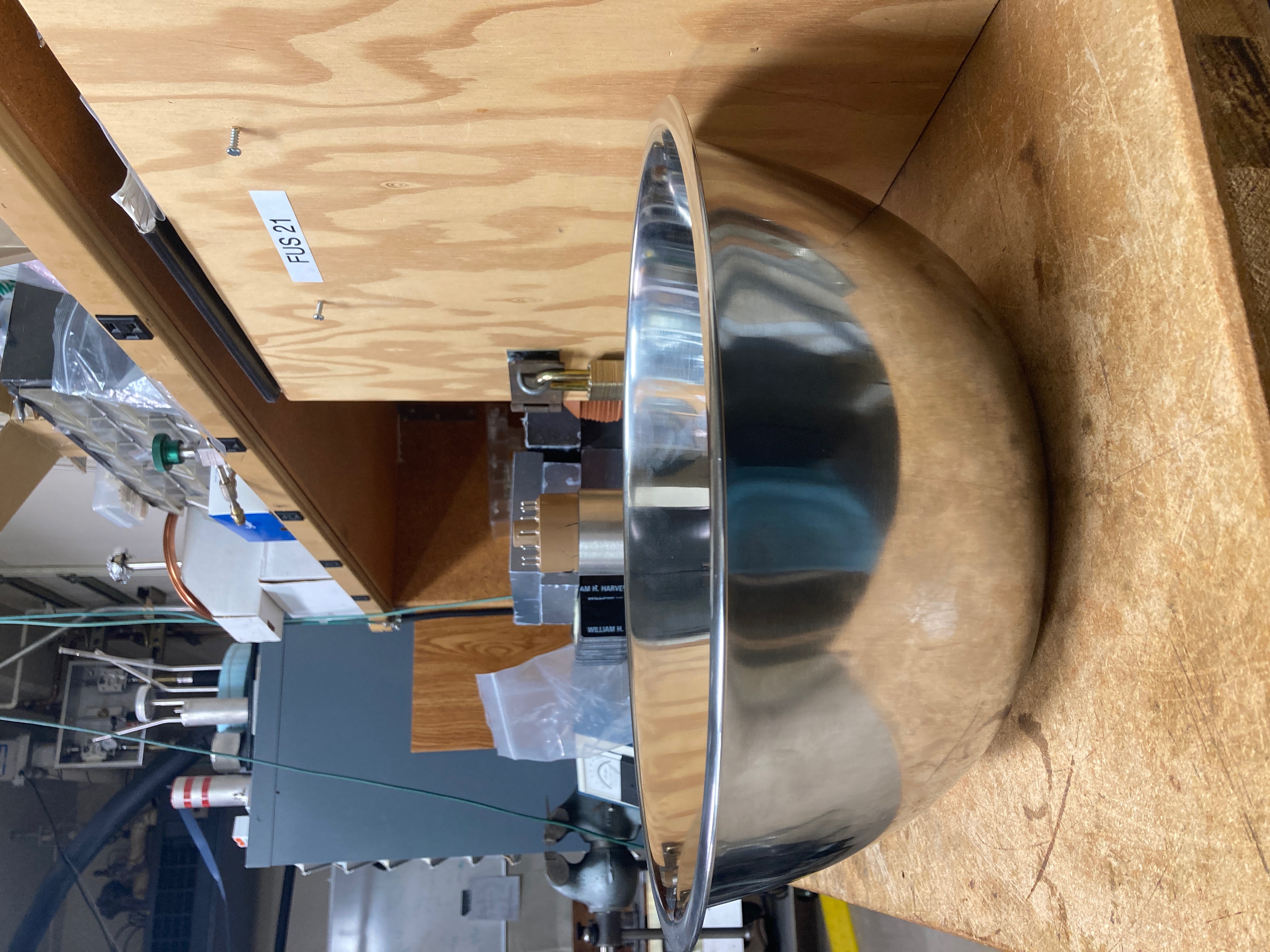}
    \qquad
    \includegraphics[angle=-90, width=0.4\linewidth]{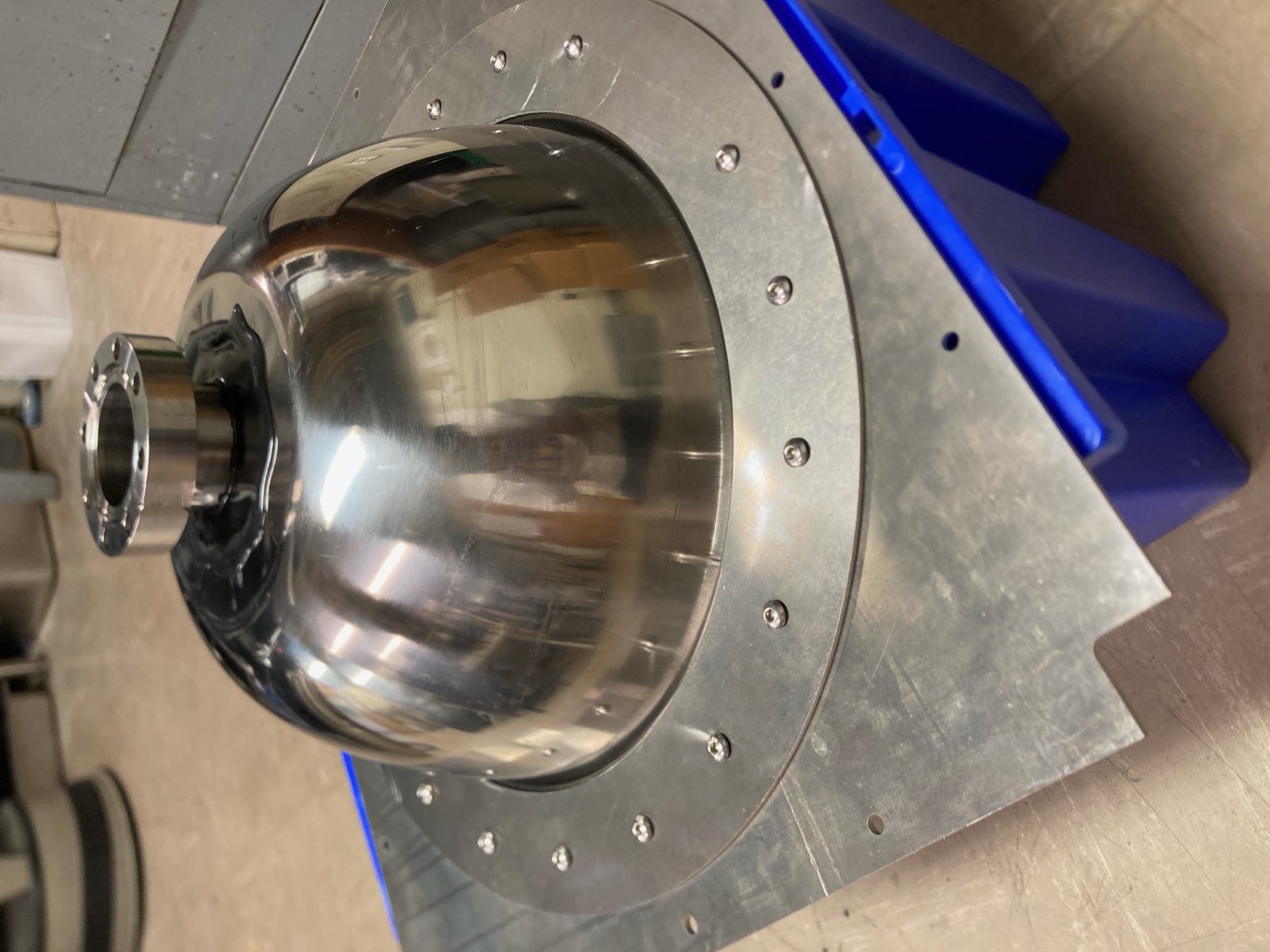}
    \caption{(Left) One of the two mixing bowls used to make the RaMEn, and (right) the assembled bowls filled with water to check the sealing mechanism.}
    \label{fig:bowls}
\end{figure}
The ESC chamber is made up of two 0.05~in thick stainless steel mixing bowls clamped together between two 1/8~in-thick aluminum plates with circular waterjet-cut openings.
A CAD model can be seen in figure~\ref{fig:cad} and construction photos in figure~\ref{fig:bowls}.
The two plates are clamped together with 20 screws equally spaced around the perimeter to seal the bowls together without any gasket material.
A test of the seal was performed by filling the joined bowls with water and checking for any leaks; after several hours, no water escaped. 
The photodiode is mounted to a ConFlat (CF) flange (DN50CF) welded together with a 5~kV rated electrical feedthrough (KJL EFT0521051) to provide electrical biasing and charge readout.
The diode sits on a PTFE (Teflon) standoff that holds it at the proper distance at the top of the drift chamber, identical to the ones used in previous designs constructed at SLAC~\cite{Anker_ESC}.
Finally, the diode signal amplification electronics sit directly on top of the CF flange and plugs into a board that we developed to be read out with a Digilent Analog Discovery Pro (ADP3250) oscilloscope.
To connect the diode flange, a CF half-nipple was welded to the top of the bowl using TIG (Tungsten Inert Gas) welding.
Due to the thinness of the bowl walls and difficulty in achieving a sturdy weld, the weld was also reinforced and sealed with Henkel Loctite Stycast Epoxy (2850 FT).

\subsection{Air and Humidity Exchange Design}
\label{sec:humidity}
\begin{figure}
    \centering
    \includegraphics[width=0.6\linewidth]{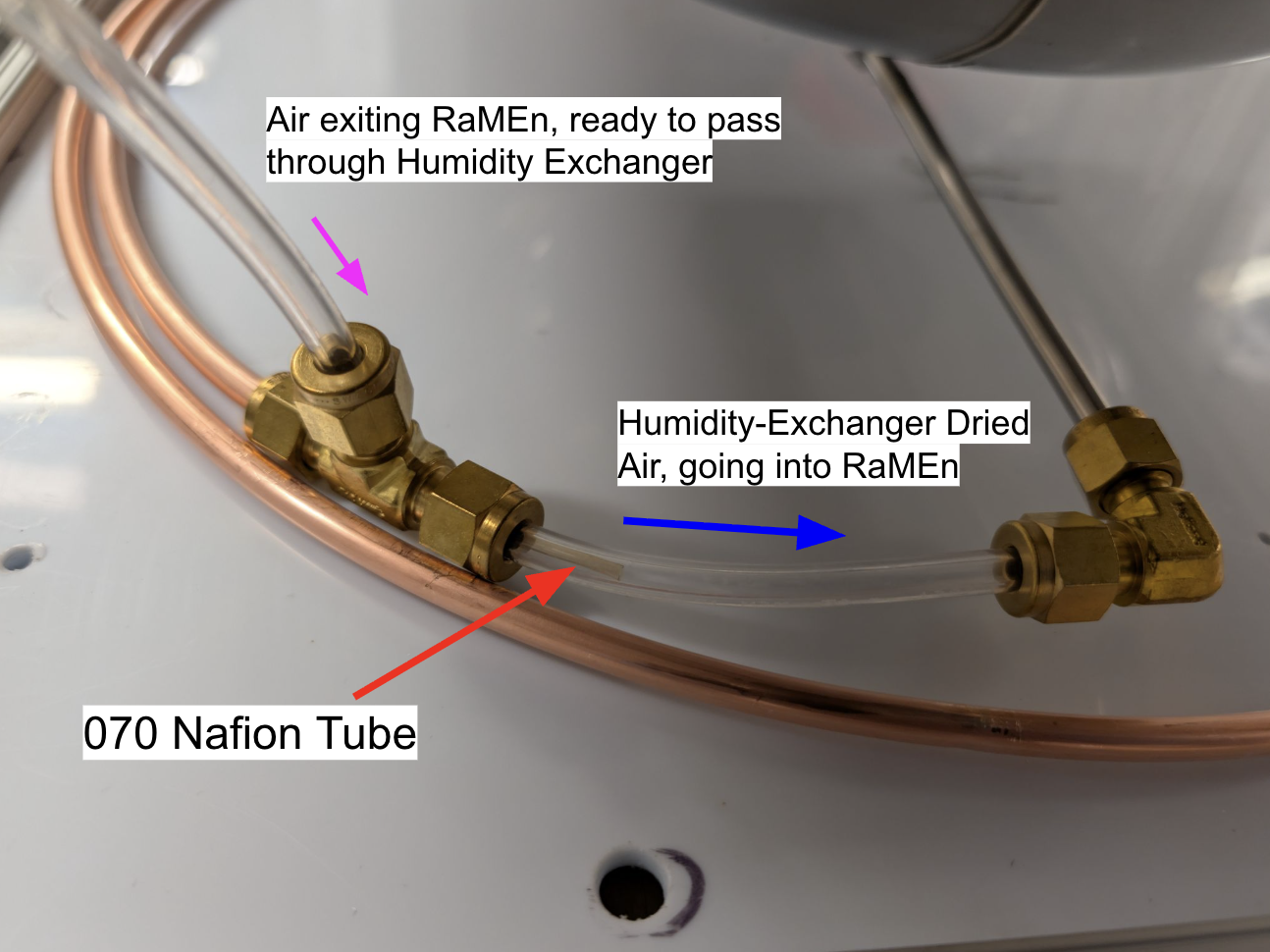}
    \caption{Image depicting the actual implementation of the Nafion humidity exchanger at the ESC entrance side.}
    \label{fig:humidity_pic}
\end{figure}
\begin{figure}
    \centering
    \includegraphics[width=0.6\linewidth]{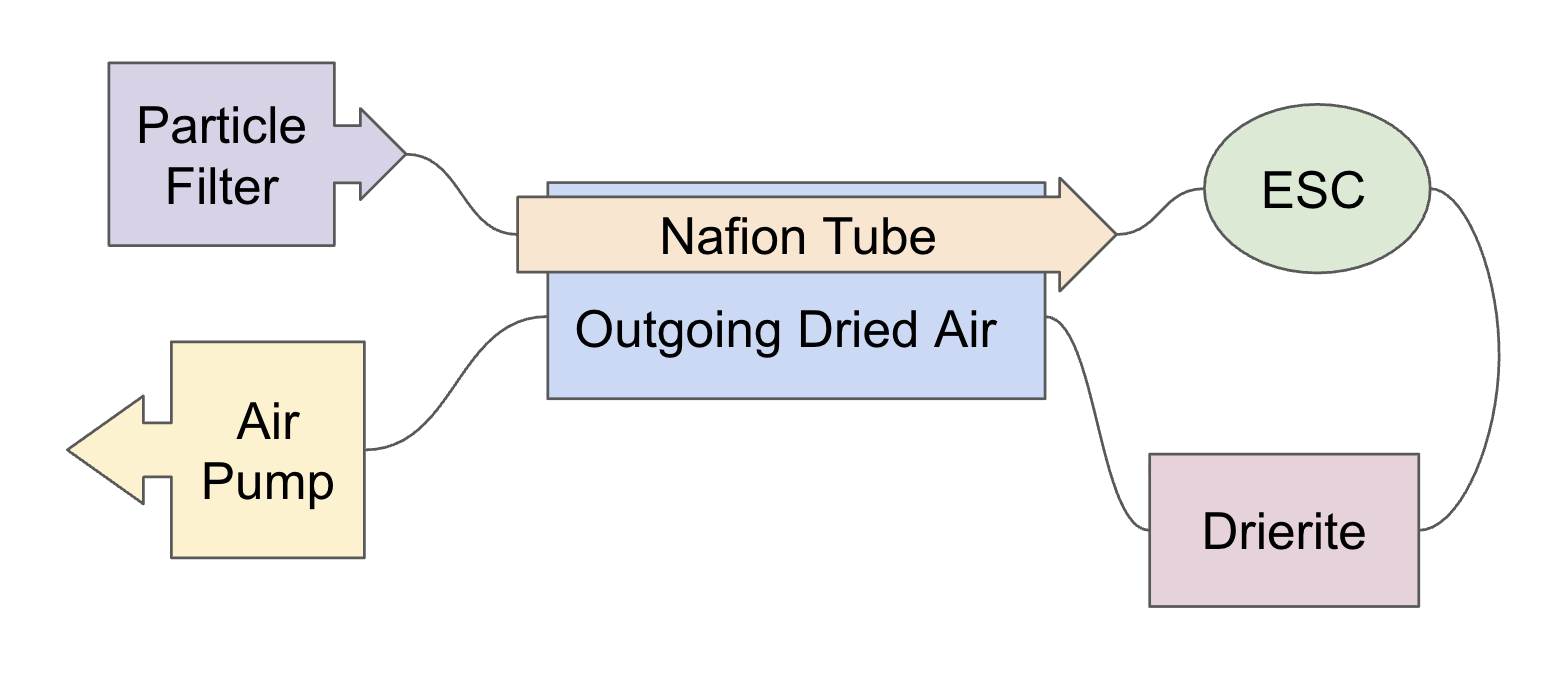}
    \caption{Schematic of the air-flow system of RaMEn.}
    \label{fig:counterflow}
\end{figure}
\begin{figure}
    \centering
    \includegraphics[width=0.9\linewidth]{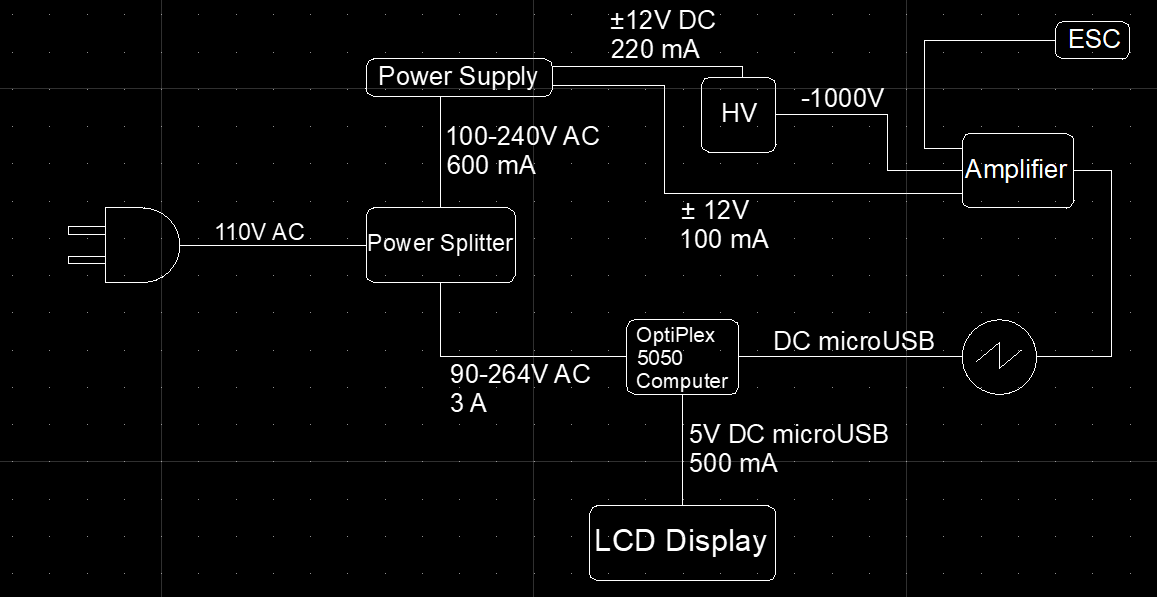}
    \caption{The RaMEn one-line electronics schematic.}
    \label{fig:qcad}
\end{figure}

A Delaman 12~V DC miniature air pump exchanges air inside the ESC, capable of moving 2--3 standard liters per minute per its specifications.
Air enters the system through an inline particle filter (McMaster-Carr 4795K1) then through a counter-flow humidity exchange system with a water-permeable Nafion\texttrademark{} tube placed inside another tube.
Nafion was chosen as it is selectively permeable to water but is largely impermeable to radon and air.
After cleanroom air enters the inner Nafion tube and exchanges humidity through its length with the air outside its volume, it then enters the ESC through a welded port at the bottom of the ESC.
Air comes out of the top of the ESC through the diode flange assembly and is then dried with a desiccant (Drierite).
Placing the desiccant downstream of the ESC prevents the radon it emanates from contributing to the measurement.
Finally, the dried air passes through the outer tube surrounding the Nafion in the counterflow design so that it can effectively exchange humidity.
Figure~\ref{fig:humidity_pic} shows a photo of the implemented humidity exchange system at the ESC entrance, where it splits between the input to the ESC and the output of the Drierite column.
The Nafion tube is visible inside the last section of the humidity exchanger as it runs through the length of the copper tube to the tee junction.
See figure~\ref{fig:counterflow} for a diagram of the air flow through the humidity exchange system. 
Figure~\ref{fig:qcad} depicts a one-line schematic of the electronic interconnections in RaMEn.

\subsection{DAQ System}
\begin{figure}[ht]
    \centering
    \includegraphics[width=0.75\linewidth]{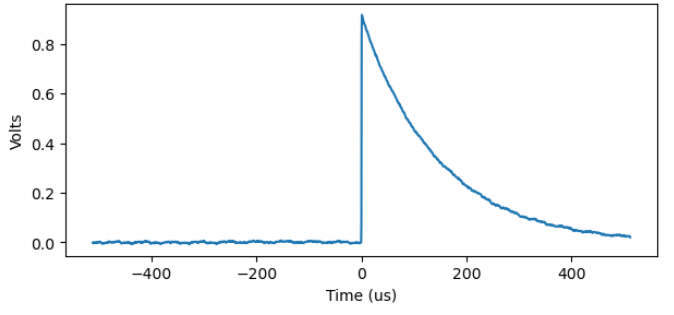}
    \caption{A typical $\alpha$-event waveform amplified with the electronics and recorded by the oscilloscope.}
    \label{fig:waveform}
\end{figure}

\begin{table}[htbp]
\centering
\caption{Parameters set on the Digilent Analog Discovery oscilloscope for RaMEn.}
\label{tab:parameters}
\vspace{6pt}
\renewcommand{\arraystretch}{1.1}
\begin{tabular}{l|l}
\hline
\textbf{Parameter} & \textbf{Value} \\
\hline
Sample rate & $7.69231 \times 10^{6}$ Hz \\[3pt]
\textbf{Trigger} & \\
Source, type, condition & Channel 1, Edge, Rising \\
Level, hysteresis, holdoff & 300 mV, Auto, 0 seconds \\[3pt]
\textbf{Channel} & \\
Range, offset & 500 mV/div, $-800$ mV \\
Attenuation, sample mode & $1\times$, Simple \\
\hline
\end{tabular}
\end{table}
RaMEn detects radon by electrostatically drifting its positively-ionized progeny to a negatively biased Hamamatsu S3204-09 large-area $18$~mm~$\times$~$18$~mm Si PIN photodiode, sitting at $-1000$~V.
As the progeny continue to decay on the diode, the emitted $\alpha$-particles can deposit energy into the diode, ionizing the silicon.
The electron-hole pairs are separated in the diode by a smaller reverse bias field established with an 80~V battery, creating a brief charge pulse~\cite{photodiode}.
Since the diode is at high voltage, a blocking capacitor is used to separate the DC bias from this small AC charge pulse.
A charge-sensitive preamplifier at ground (Cremat CR110) then converts and boosts the corresponding pulse to a signal  $\sim 1~\rm{V}$ proportional to the $\alpha$-energy deposit\footnote{Our electronics board design is available on \url{https://github.com/bungernut/ESC_Electronics}.}.
Then, the oscilloscope records and saves these voltage waveforms as TDMS files, provided that they surpass the user-defined trigger threshold.
The typical $\alpha$-event waveform is shown in figure~\ref{fig:waveform}.
The trigger threshold of $300$~mV is set to be below the relevant $\alpha$-decay energy values, but above most $\beta$-decay values, just as described in~\cite{Anker_ESC}. 
See table~\ref{tab:parameters} for other oscilloscope parameters that were set for RaMEn's data taking.

\section{Measurements and Results}
\begin{figure}[ht]
    \centering
    \includegraphics[width=1\linewidth]{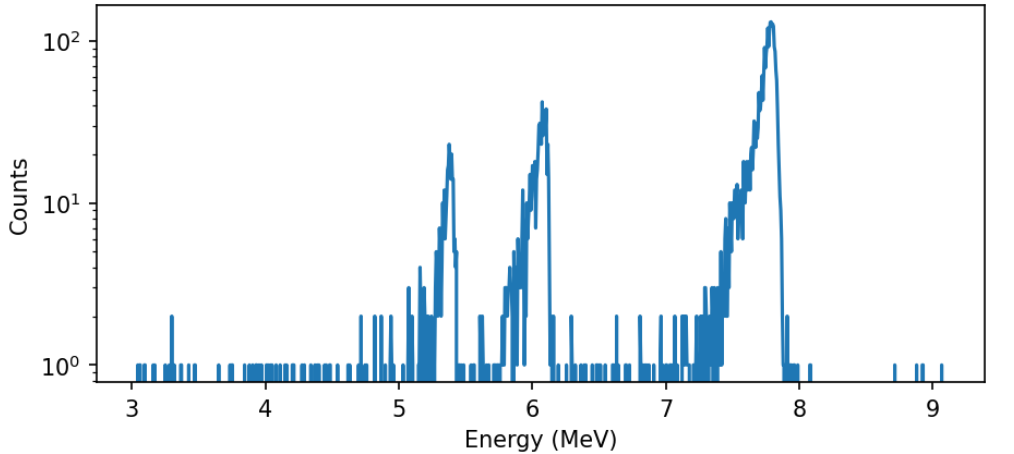}
    \caption{Voltage pulse histogram, calibrated to MeV values with the known $\alpha$-energies.}
    \label{fig:histogram}
\end{figure}

The Digilent WaveForms software is used to interface the oscilloscope with the computer, and saves triggered events to disk as full waveforms.
Then, the waveform files are processed using PyDAn\footnote{The code is open source, available at \url{https://github.com/bungernut/esc_pydan}.}, a Python-based analysis framework, and the voltage amplitudes of the peaks are extracted.
These amplitudes are then recorded in a histogram and calibrated to physical energy values using the known $\alpha$-decay energies of the revealed peaks, as seen in figure~\ref{fig:histogram}.
Calibration is done by assigning isotopes to at least two visible peaks in the \texttt{fit\_peaks} function in PyDAn (or by providing the slope and intercept from a previous run), which defines initial values of the energy scale used to fit entire spectrum. 
From here, the energy region of decays associated with $\alpha$-decays of the $^{214}\text{Po}$ isotope ($\sim$7--8~MeV) is chosen as the region of interest, as it has minimal $\alpha$-decay energy overlap with other radioactive isotope decays.

The $^{214}\text{Po}$ counts per hour are subsequently converted to radon concentrations in Bq/$\text{m}^{3}$ by dividing by the ion detection efficiency and the air sampling volume.
An ion drift efficiency was estimated by evaluating the ratio of recorded $^{218}\text{Po}$ to $^{214}\text{Po}$ decays.
Unlike $^{218}\text{Po}$, $^{214}\text{Po}$ can be collected both directly and via its charged parents ($^{214}$Pb, $^{214}$Bi), such that given the ionization fractions of the intermediate decay products, the relative number of recorded decays can constrain the ion drift efficiency.
The amount of effective radon in the air can then be extrapolated by assuming a steady-state condition with $\text{t} \to \infty$ (i.e. where the time passed becomes sufficiently large compared with relevant decay chain time constants) and solving the Bateman equations of the decay chain~\cite{bateman}.
As noted in section~\ref{sec:design}, the final efficiency factor is 50\% for the solid angle of an emitted $\alpha$-particle to enter the Si diode surface.
An approximate Poissonian error of $\sqrt{N}$ is propagated through the detection efficiency and detector volume calculations to evaluate the total uncertainty.
The measured overall ion-detection efficiency of these systems is typically 20--35\%.
A calibration method using a known $^{222}\text{Rn}$ source is still in development, and will ultimately determine the overall detection efficiency.

\begin{figure}[ht]
    \centering
    \includegraphics[width=1.0\textwidth]{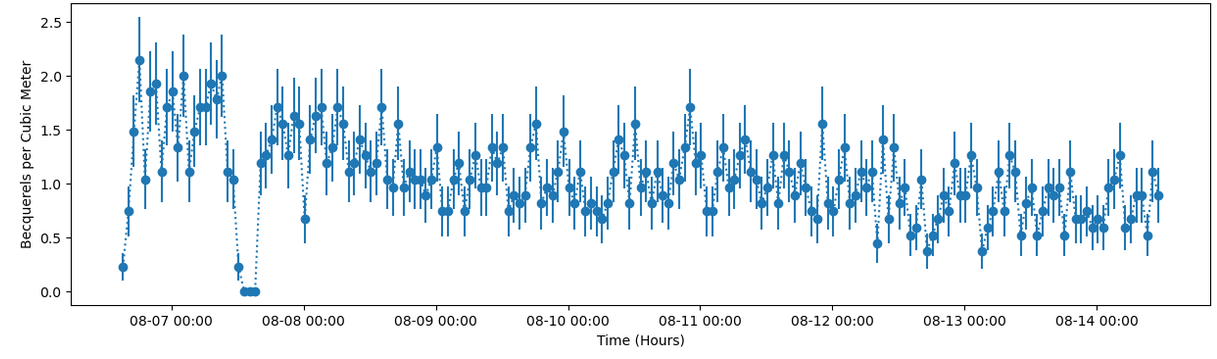}
    \caption{$^{214}\text{Po}$ levels measured hourly over the course of a week, as recorded by RaMEn. The dip in the $^{214}\text{Po}$ counts on the morning of August 8th is due to the detector being mistakenly turned off. The overall decaying trend is likely due to the lack of an integrated air pump system for this preliminary run.}
    \label{fig:polonium}
\end{figure}

Figure~\ref{fig:polonium} shows one week of hourly results from this analysis.
This is accomplished with an automated Python script that processes the previous hour's files.
After processing, the Python script outputs a value representing the approximate radon concentration in the air to a \texttt{.txt} file, which can be accessed using a Bash \texttt{tail} call.
A Graphical User Interface (GUI) is under development to automate the analysis pipeline and display recent radon counts as well as other useful metrics for monitoring the instrument.
Also planned is a Modbus TCP interface that will output the radon levels to the cleanroom monitoring system. 

\section{Discussion}
The impetus for the construction of the RaMEn is for a proposed radon-reduced cleanroom at SLAC that could be used in the fabrication of the XLZD detector~\cite{XLZD} wire-mesh grids.
Measuring radon in air using a highly sensitive and portable instrument is needed to ensure the radon reduction system is working properly during commissioning.
The grid weaving and assembly process will take several days of work to complete in the cleanroom. 
At this time, RaMEn remains a work in progress with three remaining tasks:
\begin{enumerate}
    \item Demonstrate the effectiveness of the humidity exchange system. At the moment, we have not yet installed humidity sensors that will monitor air before and after the exchanger during operations.
    \item Calibrate using a known radon source to definitively determine the detection efficiency, perhaps also at varying humidity levels.
    \item Automate the data acquisition, analysis pipeline, and finish developing GUI display to allow users to interact with the instrument. 
\end{enumerate}
There will be more work done on RaMEn to address these tasks in the coming year. 

\acknowledgments
Special thanks to the Liquid Noble Testing Facility and EXO Lab at SLAC National Accelerator Laboratory, Brian Leonardo, Paul Legaspi, Christina Yao, the Weak Interaction-Xenon Double Beta Decay (WIN-XeDBD) Group, the Science Undergraduate Laboratory Internship (SULI) program, and the U.S. Department of Energy, Office of Science and Office of Workforce Development for Teachers and Scientists (WDTS) for their space, time, advice and support.

\bibliographystyle{JHEP}
\bibliography{bibtex}
\end{document}